\documentclass[amsmath, trackchanges]{aastex702}

\begin{document}

\title{Oscillatory magnetic reconnection and its indirect link to quasi-periodic pulsations}

\author[orcid=0000-0001-5776-056X, gname=Leping, sname='Li']{Leping Li}
\affiliation{State Key Laboratory of Solar Activity and Space Weather, National Astronomical Observatories, Chinese Academy of Sciences, Beijing 100101, People's Republic of China}
\affiliation{University of Chinese Academy of Sciences, Beijing 100049, People's Republic of China}
\email[show]{lepingli@nao.cas.cn}  

\author[orcid=0000-0002-9534-1638, gname=Yijun, sname='Hou']{Yijun Hou}
\affiliation{State Key Laboratory of Solar Activity and Space Weather, National Astronomical Observatories, Chinese Academy of Sciences, Beijing 100101, People's Republic of China}
\affiliation{University of Chinese Academy of Sciences, Beijing 100049, People's Republic of China}
\email{yijunhou@nao.cas.cn}  

\author[orcid=0000-0001-6655-1743, gname=Ting, sname='Li']{Ting Li} 
\affiliation{State Key Laboratory of Solar Activity and Space Weather, National Space Science Center, Chinese Academy of Sciences, Beijing 100190, People's Republic of China}
\affiliation{University of Chinese Academy of Sciences, Beijing 100049, People's Republic of China}
\email{liting@nssc.ac.cn}

\author[orcid=0000-0001-8164-5633, gname=Xiaohong, sname='Li']{Xiaohong Li} 
\affiliation{Max Planck Institute for Solar System Research, D-37077 G\"{o}ttingen, Germany}
\email{lixiaohong@mps.mpg.de}

\author[orcid=0000-0001-5705-661X, gname=Hongqiang, sname='Song']{Hongqiang Song} 
\affiliation{School of Space Science and Technology, Shandong University, Weihai, Shandong 264209, People's Republic of China}
\email{hqsong@sdu.edu.cn}

\author[orcid=0000-0003-2047-9664, gname=Baolin, sname='Tan']{Baolin Tan}
\affiliation{State Key Laboratory of Solar Activity and Space Weather, National Astronomical Observatories, Chinese Academy of Sciences, Beijing 100101, People's Republic of China}
\affiliation{University of Chinese Academy of Sciences, Beijing 100049, People's Republic of China}
\email{bltan@nao.cas.cn}  

\author[orcid=0000-0001-9921-0937, gname=Hardi, sname='Peter']{Hardi Peter} 
\affiliation{Max Planck Institute for Solar System Research, D-37077 G\"{o}ttingen, Germany}
\email{peter@mps.mpg.de}

\author[orcid=0000-0002-9270-6785, gname=Lakshmi Pradeep, sname='Chitta']{Lakshmi Pradeep Chitta} 
\affiliation{Max Planck Institute for Solar System Research, D-37077 G\"{o}ttingen, Germany}
\email{chitta@mps.mpg.de}

\author[orcid=0000-0003-4804-5673, gname=Zhenyong, sname='Hou']{Zhenyong Hou} 
\affiliation{School of Earth and Space Sciences, Peking University, Beijing 100871, People's Republic of China}
\email{zhenyonghou@pku.edu.cn}

\author[orcid=0000-0001-9493-4418, gname=Yuandeng, sname='Shen']{Yuandeng Shen} 
\affiliation{State Key Laboratory of Solar Activity and Space Weather, School of Aerospace, Harbin Institute of Technology, Shenzhen 518055, People's Republic of China}
\email{ydshen@hit.edu.cn}

\author[orcid=0000-0001-9597-3726, gname=Henrik, sname='Eklund']{Henrik Eklund} 
\affiliation{European Space Agency (ESA), European Space Research and Technology Centre (ESTEC), Keplerlaan 1, 2201 AZ Noordwijk, The Netherlands}
\email{Henrik.Eklund@esa.int}

\author[orcid=0009-0008-8667-8600, gname=Jinxuan,sname='Ouyang']{Jinxuan Ouyang}
\affiliation{State Key Laboratory of Solar Activity and Space Weather, National Astronomical Observatories, Chinese Academy of Sciences, Beijing 100101, People's Republic of China}
\affiliation{University of Chinese Academy of Sciences, Beijing 100049, People's Republic of China}
\email{ouyangjx@bao.ac.cn}  

\author[orcid=0000-0001-8228-565X, gname=Guiping,sname='Zhou']{Guiping Zhou}
\affiliation{State Key Laboratory of Solar Activity and Space Weather, National Astronomical Observatories, Chinese Academy of Sciences, Beijing 100101, People's Republic of China}
\affiliation{University of Chinese Academy of Sciences, Beijing 100049, People's Republic of China}
\email{gpzhou@nao.cas.cn}  

\begin{abstract}

Oscillatory magnetic reconnection, particularly its periodic evolutionary behavior, has been extensively studied in numerical simulations but rarely directly observed. 
It has long been proposed to explain quasi-periodic pulsations (QPPs) in solar and stellar flares.
This scenario, however, lacks robust supporting observational evidence. 
In this Letter, using the high-resolution Solar Orbiter data on 5~October 2024, we report a multi-cycle oscillatory reconnection event, and explore its physical link to QPPs. 
The coronal loops and their connecting magnetic fields indicate the presence of a fan-spine null-point magnetic field configuration.
At the coronal null points, magnetic reconnection takes place, and the current sheet undergoes seven orthogonal orientation oscillations within one hour, providing clear observational evidence for oscillatory reconnection. 
The oscillation periods range from 8.9--25~min with a mean value of 16.8~min, which are longer than the typical QPP periods observed in solar flares, i.e., from a few seconds to several minutes. 
Within the current sheet, plasmoids form quasi-periodically, propagate along it bidirectionally, and then travel further along the reconnection loops. 
By analyzing each phase of the oscillatory reconnection, we identify QPPs with peak periods of 24.6, 41.4, 58.2, and 98.4~s, consistent with the typical periods of solar-flare QPPs. 
These QPPs coincide temporally with the plasmoid formation, rather than with the global current sheet oscillation. 
Our results suggest that flare QPPs are not driven by global oscillatory reconnection, but by plasmoid generation and/or plasmoid-mediated reconnection within this oscillatory reconnection process.

\end{abstract}


\section{Introduction}\label{sec:introduction} 

Magnetic reconnection reconfigures magnetic field topology, and is essential for the rapid release of magnetic energy and its conversion into other forms, e.g., thermal and kinetic energy, in cosmic magnetized plasmas \citep{Priest2000, 2021RSPSA47700949L}.
In solar physics, it is thought to drive various activities, such as flares, filament eruptions, and coronal mass ejections \citep{1999ApSS264129S, 2000JGR1052375L, 2011LRSP81C}.
Remote-sensing observations have revealed many reconnection signatures, including current sheet (CS), reconnection inflows/outflows, plasmoid ejections, and coronal structural reconfiguration \citep{2012ApJ747L40S, 2012ApJ745L6T, 2013NatPh9489S}.

Oscillatory reconnection (OR), a time-dependent reconnection regime first reported in 2D X-type null point simulations \citep{1991ApJ371L41C}, features periodic reversals of 
magnetic connectivity, topology, and CS orientation, yielding alternating directions of 
reconnection inflow and outflow.
OR has been suggested to explain numerous (quasi-) periodic phenomena, notably quasi-periodic pulsations (QPPs) in solar and stellar flares \citep{2018SSRv21445M, 2026NatAs1054A}.
Ubiquitous across all flare phases and wavebands, QPPs exhibit typical periods from a few seconds to several minutes \citep{2009SSRv149119N, 2021SSRv21766Z}. 

Numerous OR simulations have explored its periodic nature.
Driven by an external fast-propagating magnetoacoustic wave pulse, OR has been demonstrated in 2D X-point simulations, and subsequently extended to 2.5D and 3D null-point models with more realistic physical effects \citep{2009AA493227M, 2017ApJ8442T, 2024ApJ965133T}.
OR can also be initiated in a self-consistent, intrinsic manner: in 2.5D simulations, it arises when an initially buoyant flux tube emerges into a pre-existing vertical magnetic field; in 2D simulations, it occurs when two flux ropes coalesce and merge into a single one \citep{2025ApJ987148W, 2022MNRAS5135224S, 2024PhPl31j2903S}.
Since its inherent periodicity depends exclusively on background plasma properties, OR offers a potential diagnostic tool for coronal seismology \citep{2023ApJ943131K}.

A few OR observations have been reported previously. 
\citet{2019ApJ874146H} found breakout reconnection reversal preceding a jet, with two orthogonal CSs, i.e., a horizontal CS followed by a vertical CS.
Here, ``horizontal'' and ``vertical'' refer to the east-west (EW) and north-south (NS) directions within the field-of-view (FOV) plane, respectively, not to their conventional meanings with respect to the local gravity direction.
To avoid confusion, in this study we adopt CS$_{\mathrm{EW}}$ and CS$_{\mathrm{NS}}$ instead of horizontal and vertical CSs.
During OR, the CS$_{\mathrm{EW}}$ shortens before elongating orthogonally to form the CS$_{\mathrm{NS}}$ \citep{2019ApJ874146H}.
\citet{2019ApJ874L27X} presented small-scale OR, with two CS$_{\mathrm{NS}}$s and two CS$_{\mathrm{EW}}$s forming alternately.
\citet{2023ApJ944161S} reported a filament formed by small-scale reconnection, which exhibits OR with two CS$_{\mathrm{EW}}$s and a CS$_{\mathrm{NS}}$.
Recently, using images from the High-Resolution Extreme Ultraviolet (EUV) Imager (HRI$_{\mathrm{EUV}}$) of the EUV Imager \citep[EUI;][]{2020AA642A8R} on board Solar Orbiter \citep[SolO;][]{2020AA642A1M}, \citet{2025ApJ986197H} presented an OR event at a coronal bright point with a CS$_{\mathrm{NS}}$ and a CS$_{\mathrm{EW}}$.

Only one reconnection reversal, i.e., half an OR cycle, was identified in \citet{2019ApJ874146H, 2025ApJ986197H}, with roughly estimated periods of $\sim$32 and $\sim$40~min, hindering thorough investigation of OR periodic evolution. 
Three and two reconnection reversals are detected in \citet{2019ApJ874L27X} and \citet{2023ApJ944161S}, albeit with much longer periods of $\sim$3.4--10.3 and $\sim$24~hr, respectively.
These periods are significantly longer than those of QPPs observed in solar flares.

In this Letter, employing ultrahigh spatial- and temporal-resolution SolO/EUI HRI$_{\mathrm{EUV}}$ images, we report an OR event with seven reconnection reversals within 1~hr, representing the clearest multi-cycle OR detected to date. 
Such unprecedented observations allow us to investigate the characteristic periodicity of OR and its physical link to QPPs.

\section{Observations}\label{sec:observations}

SolO data, conducted under the SolO Observing Plan: R\_SMALL\_MRES\_MCAD\_AR-Long-Term, are employed. 
On 5~October 2024, SolO resided at 0.31~au from the Sun, with a $\sim$73.3$^{\circ}$ angle between the Sun-Earth and Sun-SolO lines (Figure~\ref{fig:general_information}(a)). 
The OR event lies in the southeastern solar-disk quadrant at $\sim$S11.5~E36.5 as seen within the SolO FOV (Figures~\ref{fig:general_information}(a)--(b)), and is therefore inaccessible to near-Earth and ground-based observations.

SolO/EUI comprises two complementary telescopes: the Full Sun Imager (FSI), capturing the transition region and lower corona in EUV passbands of 174 (Fe~{\sc{ix/x}}, $\sim$0.8--1.1~MK) and 304~\AA\ (He~{\sc{ii}}, $\sim$0.05~MK), and the HRI$_{\mathrm{EUV}}$, providing targeted, high-resolution 174~\AA\ coronal images. 
Here, the time cadence and plate scale of FSI 174~\AA\ and HRI$_{\mathrm{EUV}}$ images are 10~min and 10~s, and 4$\farcs$44~pixel$^{-1}$ and 0$\farcs$492~pixel$^{-1}$, respectively; the latter resolves coronal structures down to $\sim$111~km~pixel$^{-1}$ at 0.31~au on the solar surface. 

The Polarimetric and Helioseismic Imager \citep[PHI;][]{2020AA642A11S} on board SolO includes the High Resolution Telescope \citep[HRT;][]{2018SPIE10698E4NG} for fine-scale measurements of photospheric vector magnetic field and line-of-sight (LOS) velocity. 
We employ level-2 HRT data with 1~hr cadence, a 1792$\times$1792 pixel FOV, and 0$\farcs$5~pixel$^{-1}$ angular sampling ($\sim$112~km~pixel$^{-1}$ at 0.31~au at the disk center).

\section{Results}\label{sec:results}

The FSI 174~\AA\ image in Figure~\ref{fig:general_information}(b) shows the southeastern quadrant of the Sun. 
Figures~\ref{fig:general_information}(c) and (e) illustrate the coronal structures and LOS magnetic field in the region-of-interest, whose close-up views are presented in Figures~\ref{fig:general_information}(d) and (f).

A negative magnetic field N1, with magnetic flux and mean strength of $-$8.9$\times$10$^{19}$~Mx and $-$427~G, is enclosed by positive ones P1 and P2, with fluxes and strengths of 1.4$\times$10$^{20}$ and 5.8$\times$10$^{18}$~Mx and 436 and 291~G, respectively (green and blue dashed ellipses in Figure~\ref{fig:general_information}(f)).
Here, magnetic fields above the detection threshold of 10~G (the LOS magnetic field sensitivity of PHI) are utilized in our measurements.
This suggests the existence of a fan-spine null-point magnetic field configuration \citep{2019ApJ8714H, 2021RAA21255L}.
Loops L1 and L2 connect outer positive fields P1 and P2 to a remote negative one N2 (green dotted ellipses in Figures~\ref{fig:general_information}(c) and (e)), with flux and strength of $-$2.5$\times$10$^{19}$~Mx and $-$82~G, while loops L3 and L4 link outer positive fields P2 and P1 to the inner negative one N1 (Figures~\ref{fig:general_information}(c)--(f)).
These loops L1--L4 constitute the fan-spine null-point configuration, confirming what is suggested by the associated magnetic field distribution (see also the schematic diagrams in Figure~\ref{fig:cartoon}).
Moreover, the total magnetic flux (1.46$\times$10$^{20}$~Mx) of positive fields P1 and P2 is slightly larger than that (1.14$\times$10$^{20}$~Mx) of negative ones N1 and N2.

At null points of the fan-spine configuration, a CS forms (Figure~\ref{fig:general_information}(d)). 
The CS length is derived from the distance between the two cusp-shaped structures at its ends, marked by blue pluses in Figure~\ref{fig:general_information}(d). 
Multiple measurements are taken. We adopt the mean value as the CS length and the standard deviation as the measurement error, which reflects the uncertainty in identifying the cusp structure positions.
Following previous studies \citep[e.g.,][]{2016NatPh12847L, 2022ApJ93585L, 2019ApJ874146H, 2025ApJ986197H, 2019ApJ874L27X}, we define the CS width as the transverse extent of this long, narrow, ribbon-like CS.
For the width measurement, we extract an intensity profile across the CS at its midpoint, perpendicular to its length, from the HRI$_{\mathrm{EUV}}$ image (see the green line CD in Figure~\ref{fig:general_information}(d) and the diamonds in the inset panel).
A linear-background Gaussian fit (the red curve in the inset panel) is applied to the intensity profile, with its FWHM adopted as the CS width and the fitting standard error as the uncertainty.
The quoted uncertainties---sample standard deviation from repeated manual measurements for lengths, and Gaussian fitting standard error for widths---do not incorporate the systematic spatial resolution limit imposed by the HRI$_{\mathrm{EUV}}$ pixel scale.
Note that the measured width corresponds to the hot plasma sheath surrounding the CS, produced by conduction fronts \citep{2010ApJ...721.1547R}, rather than to the intrinsic CS width itself; moreover, this width, as the smallest dimension of the CS plane, is most sensitive to the viewing angle---where even a small change in viewpoint can produce a large change in the apparent width---and to the degree of warping/bending of the CS, and thus provides only an upper limit on the intrinsic CS width.
Under the steady-state Sweet--Parker approximation \citep{1957JGR....62..509P, 1958IAUS....6..123S}, which assumes a single elongated CS with uniform resistivity within laminar magnetohydrodynamic (MHD) reconnection, the reconnection rate is approximately equal to the width-to-length aspect ratio of the CS \citep{2021ApJ908213L, 2022ApJ93585L}.

Within the CS, plasmoids formed quasi-periodically, propagated bidirectionally, and then moved along the newly reconnected loops (see the blue solid arrows in Figure~\ref{fig:general_information}(d) and its online animated version).
Along direction AB within the pink rectangle in Figure~\ref{fig:general_information}(c), we make a time slice of HRI$_{\mathrm{EUV}}$ images, and show it in Figure~\ref{fig:measurements}(a).
Propagation of two plasmoid groups, with average speeds of 120 and 127~km~s$^{-1}$, is clearly identified (red dotted lines in Figure~\ref{fig:measurements}(a)).
Under the assumption of radial propagation, we correct for geometric projection shortening and obtain the deprojected speeds of 195 and 206~km~s$^{-1}$, respectively, both smaller than the typical coronal Alfv\'en speed of $\sim$1000~km~s$^{-1}$ \citep{2005LRSP....2....3N}.
Along the red dashed line, the 174~\AA\ intensity profile is calculated and shown as the blue curve.
For the two plasmoid groups, with $\sim$260~s duration, three peaks of the intensity profile are identified for each group (cyan and green pluses).
The intervals between adjacent peaks are 40 and 30~s (mean 35~s) for the earlier group, and 30 and 20~s (mean 25~s) for the later group, indicating quasi-periodic plasmoid formation with periods of 20--40~s.

Figure~\ref{fig:oscillatory_reconnection} shows temporal evolution of the reconnection region within the cyan rectangle in Figure~\ref{fig:general_information}(d).
From 09:00~UT, a CS$_{\mathrm{NS}}$ (CS$_{\mathrm{NS,1}}$) formed between loops L1 and L3 (red and blue dotted lines in Figure~\ref{fig:oscillatory_reconnection}(a)).
It then changed to a CS$_{\mathrm{EW}}$ (CS$_{\mathrm{EW},1}$) between loops L2 and L4 (pink and green dotted lines in Figure~\ref{fig:oscillatory_reconnection}(b)), indicating reconnection reversal, i.e., OR, at the null points.
It subsequently reverted to a CS$_{\mathrm{NS}}$ (CS$_{\mathrm{NS,2}}$) between loops L1 and L3 (Figure~\ref{fig:oscillatory_reconnection}(c)).
CS$_{\mathrm{NS,2}}$ then changed again to a CS$_{\mathrm{EW}}$ (CS$_{\mathrm{EW,2}}$) between loops L2 and L4 (Figure~\ref{fig:oscillatory_reconnection}(d)).
From $\sim$09:24 to $\sim$09:33~UT, a surge occurred west of the reconnection region and propagated eastward, obscuring the reconnection region (online animated version of Figure~\ref{fig:general_information}(d)).
Thereafter, the CS repeatedly changed its orientation orthogonally (Figures~\ref{fig:oscillatory_reconnection}(e)--(h)).
The lengths, widths, and reconnection rates of CS$_{\mathrm{NS,1}}$--CS$_{\mathrm{NS,4}}$ and CS$_{\mathrm{EW,1}}$--CS$_{\mathrm{EW,4}}$ are plotted in Figures~\ref{fig:measurements}(b)--(d). 
The red and blue diamonds represent CS$_{\mathrm{NS,1}}$--CS$_{\mathrm{NS,4}}$ and CS$_{\mathrm{EW,1}}$--CS$_{\mathrm{EW,4}}$, respectively. 

For CS$_{\mathrm{NS}}$s, CS$_{\mathrm{EW}}$s, and all CSs, the lengths range from 608--954, 575--963, and 575--963~km, with mean values of 763, 749, and 756~km (Figure~\ref{fig:measurements}(b)).
The widths are in the range of 205--271, 290--352, and 205--352~km, with mean values of 236, 310, and 273~km (Figure~\ref{fig:measurements}(c)).
The reconnection rates range from 0.22--0.43, 0.3--0.52, and 0.22--0.52, with mean values of 0.33, 0.43, and 0.38 (Figure~\ref{fig:measurements}(d)).
The lengths of CS$_{\mathrm{EW}}$s and CS$_{\mathrm{NS}}$s are similar.
However, both the widths and reconnection rates of CS$_{\mathrm{EW}}$s are larger than those of CS$_{\mathrm{NS}}$s.
Under the above operational definitions of the CS length, width, and reconnection rate, for measurements of these ribbon-like CSs, the measured lengths are affected by geometric projection shortening and serve as lower limits, whereas the measured widths depend strongly on the viewing geometry and thus serve as upper limits; consequently, the corresponding reconnection rates represent upper limits.
CS$_{\mathrm{EW}}$s and CS$_{\mathrm{NS}}$s are oriented differently, resulting in different geometric projection shortening.
For simplicity, by assuming that all the CSs extend radially, their lengths, and thus the reconnection rates, can be corrected for geometric projection shortening.
The measured widths are not similarly corrected, as they are derived from radiative FWHM rather than direct geometric distances.
The deprojected lengths range from 933--1563~km, with a mean value of 1227~km, and the corrected reconnection rates span 0.15--0.36, with a mean value of 0.26.

During the OR, the CS is not always clearly detected.
When the overall loop topology remains unchanged regardless of whether a CS$_{\mathrm{NS}}$ (CS$_{\mathrm{EW}}$) is observed, we conclude that reconnection occurs at the interface between loops L1 and L3 (L2 and L4) with the CS$_{\mathrm{NS}}$ (CS$_{\mathrm{EW}}$) (see Figure~\ref{fig:cartoon}).  
Figure~\ref{fig:measurements}(f) shows the temporal evolution of CS orientations.
Red (blue) diamonds represent CS$_{\mathrm{NS}}$s (CS$_{\mathrm{EW}}$s), cyan ones mark the interval when the surge blocked the reconnection region, and green ones indicate periods when the overall topology was not discernible.
CS$_{\mathrm{NS,1}}$--CS$_{\mathrm{NS,4}}$ lifetimes ($\sim$1.2, 1.0, 2.7, and 4.3~min) are much shorter than those of CS$_{\mathrm{EW,1}}$--CS$_{\mathrm{EW,4}}$ ($\sim$7.5, 12.8, 7.5, and 11.0~min) (Figure~\ref{fig:measurements}(e)). 
Here, two time cadences ($\pm$20~s) are taken as lifetime uncertainty.

Figure~\ref{fig:measurements}(f) shows the 174~\AA\ light curve (black line) of the reconnection region (white rectangle in Figure~\ref{fig:oscillatory_reconnection}(e)).
Excluding shorter-lived CS$_{\mathrm{NS,1}}$ and CS$_{\mathrm{NS,2}}$, distinct peaks of the light curve are evidently detected, corresponding separately to CS$_{\mathrm{EW,1}}$ (09:03:02~UT), CS$_{\mathrm{EW,2}}$ (09:16:12~UT), CS$_{\mathrm{NS,3}}$ (09:34:12~UT), CS$_{\mathrm{EW,3}}$ (09:41:12~UT), CS$_{\mathrm{NS,4}}$ (09:47:02~UT), and CS$_{\mathrm{EW,4}}$ (09:57:12~UT)(blue and red arrows).
For CS$_{\mathrm{NS,1}}$ and CS$_{\mathrm{NS,2}}$, peaks are approximated by midpoints (09:00:37 and 09:09:32~UT) (pink arrows).
Peak intervals yield OR periods of $\sim$13.2, 25, and 16~min for CS$_{\mathrm{EW}}$s, and $\sim$8.9, 24.7, and 12.8~min for CS$_{\mathrm{NS}}$s, ranging from 8.9--25~min, with a mean value of 16.8~min.

We further calculate the 174~\AA\ light curve of the reconnection region for each OR phase.
Six light curves, excluding shorter-lived CS$_{\mathrm{NS,1}}$ and CS$_{\mathrm{NS,2}}$, are analyzed.
Four of them, extracted from red, blue, green, and purple rectangles in Figures~\ref{fig:oscillatory_reconnection}(d) and (f)--(h), appear as black lines in Figures~\ref{fig:periods}(a), (d), (g), and (j), respectively.
For each light curve, we compute Fourier power spectra via fast Fourier transformation, and derive candidate periods spanning twice the time cadence to half the time duration \citep{2023ApJ94416G, 2026ApJS28517F}.
For every candidate period, we use a boxcar wider than three times the period to obtain a smoothed light curve (blue lines in Figures~\ref{fig:periods}(a), (d), (g), and (j)).
Detrending is performed by subtracting the smoothed curve; residuals are plotted as purple lines in Figures~\ref{fig:periods}(b), (e), (h), and (k).
Employing wavelet analysis \citep{1998BAMS7961T}, we retrieve periodicity from detrended light curves.
We adopt the standard ``wavelet.pro" routine in the Solar Software \citep[SSW;][]{1998SoPh..182..497F} package, with the ``Morlet" function as the mother function.
Wavelet power spectra are displayed in Figures~\ref{fig:periods}(c), (f), (i), and (l).
Four peak periods at 24.6, 41.4, 58.2, and 98.4~s are clearly identified, marked by pink dotted/dashed lines.
These significant periodic components are QPP signatures, with strong (weak) signals in light curves of CS$_{\mathrm{NS,4}}$ (CS$_{\mathrm{EW,2}}$ and CS$_{\mathrm{NS,3}}$), CS$_{\mathrm{EW,4}}$ (CS$_{\mathrm{EW,1}}$), CS$_{\mathrm{EW,2}}$ (CS$_{\mathrm{NS,3}}$), and CS$_{\mathrm{EW,2}}$--CS$_{\mathrm{EW,4}}$, respectively.
Joint inspection of reconnection-region evolution and light curves shows QPPs are linked to plasmoids produced during OR.

\section{Summary and discussions}\label{sec:summary}

Employing high-resolution SolO/EUI and PHI data, we report an OR between loops at the null points of a fan-spine magnetic topology, and investigate QPPs during the OR.
On 5 October 2024, loops L1--L4 and their connecting magnetic fields P1--P2 and N1--N2 exhibit a fan-spine configuration.
At the null points, the CS formed, and seven reconnection reversals occurred within $\sim$1~hr, indicating an unambiguous observation of OR.
CS$_{\mathrm{NS}}$s and CS$_{\mathrm{EW}}$s have similar lengths; however, the widths and reconnection rates of CS$_{\mathrm{NS}}$s are both smaller than those of CS$_{\mathrm{EW}}$s.
Plasmoids formed in groups and intermittently within the CSs, propagated bidirectionally, and moved further along the newly reconnected loops. 
Each group shows periods of 20--40~s. 
The CS$_{\mathrm{NS}}$ lifetimes range from 1.0--4.3~min, much shorter than those of CS$_{\mathrm{EW}}$s (7.5--12.8~min).
The OR periods fall in the range of 8.9--25~min, with a mean value of 16.8~min.
For each OR phase, QPPs are detected with peak periods of 24.6, 41.4, 58.2, and 98.4~s. 

\begin{figure}[h]
\centering
\includegraphics[width=1.0\textwidth]{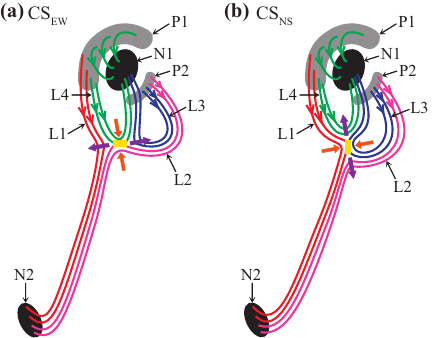}
\caption{Schematic diagrams of the OR.
(a)--(b) Magnetic-field topology with the CS$_{\mathrm{EW}}$ and CS$_{\mathrm{NS}}$ indicated by yellow rectangles.
Black ellipses N1--N2 and gray lines P1--P2 separately represent negative and positive magnetic fields.
Red, pink, blue, and green lines show the field lines of loops L1--L4, with arrows indicating magnetic-field directions.
Orange (purple) arrows denote reconnection inflows (outflows).}
\label{fig:cartoon}
\end{figure}

Schematic diagrams are presented in Figure~\ref{fig:cartoon} to illustrate OR between loops at null points of the fan-spine magnetic configuration. 
During the OR phase involving a CS$_{\mathrm{EW}}$ (Figure~\ref{fig:cartoon}(a)), loops L2 and L4 move toward each other (orange arrows), with a CS$_{\mathrm{EW}}$ forming at their interface (yellow ellipse).
Reconnection at the CS$_{\mathrm{EW}}$ generates newly reconnected loops L1 and L3, which subsequently recede from each other (purple arrows).
In the subsequent phase (Figure~\ref{fig:cartoon}(b)), the newly formed loops L1 and L3 approach each other (orange arrows), with a CS$_{\mathrm{NS}}$ forming at their interface (yellow ellipse).
Reconnection at the CS$_{\mathrm{NS}}$ then produces newly reconnected loops L2 and L4, which separate from each other afterward (purple arrows).
This process signifies reconnection reversal, i.e., OR, that repeats continuously.

A multi-cycle OR with seven reconnection reversals within $\sim$1~hr is identified, which has been proposed to explain QPPs in solar flares \citep{2021SSRv21766Z}.
It occurred at null points of a fan-spine configuration, similar to those reported in \citet{2019ApJ874146H} and \citet{2019ApJ874L27X}.
OR periods range from 8.9--25~min, with a mean value of 16.8~min.
These values are consistent with longer periods from OR simulations \citep{2009AA493227M, 2017ApJ8442T, 2025ApJ987148W, 2023ApJ943131K}, but are significantly shorter than those previously reported in observations \citep{2019ApJ874146H, 2025ApJ986197H, 2019ApJ874L27X, 2023ApJ944161S}.
Nevertheless, they remain considerably longer than characteristic QPP periods in solar flares \citep{2018SSRv21445M}.

\begin{figure}
\centering
\includegraphics[width=0.78\textwidth]{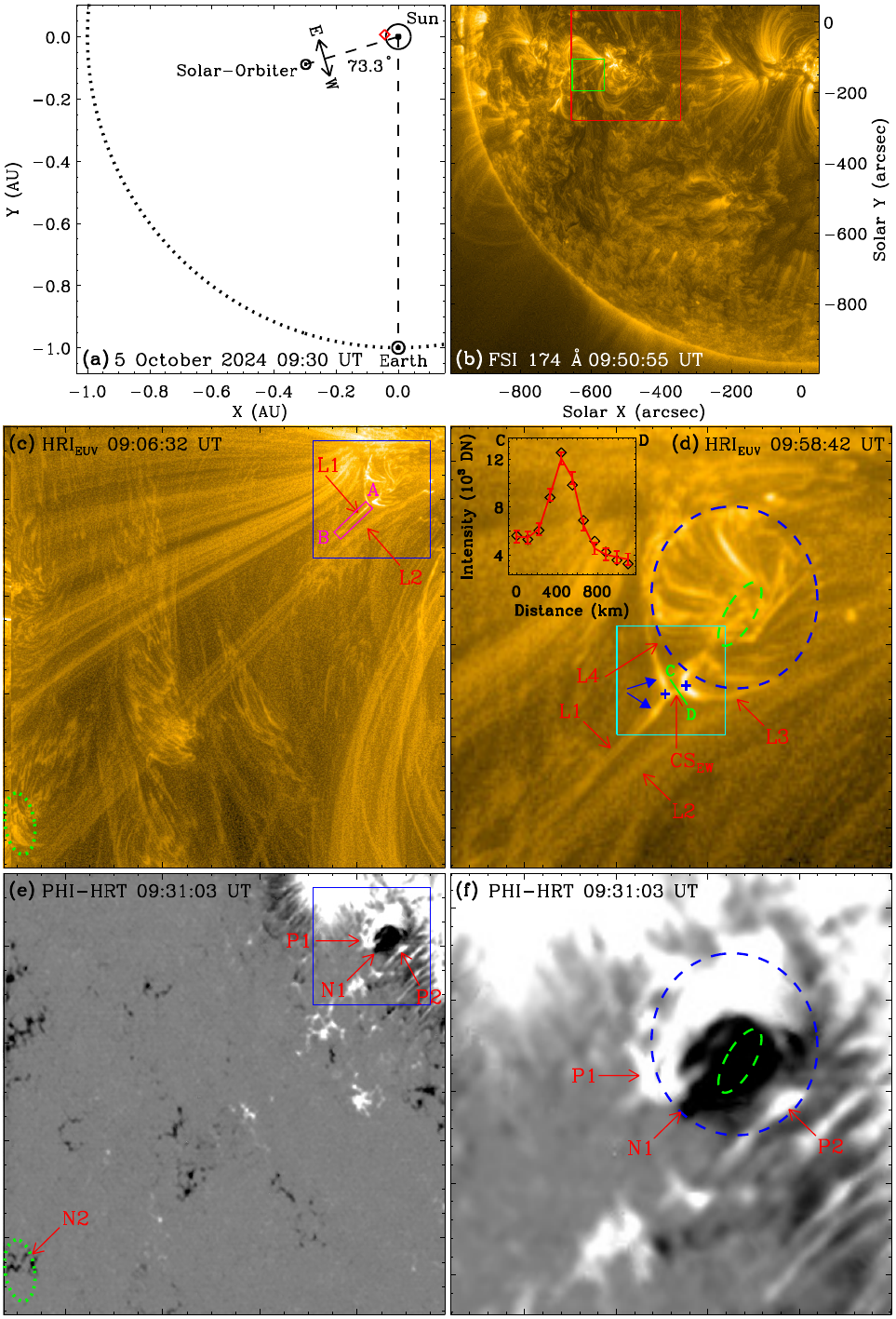}
\caption{General information of the OR.
(a) SolO position at 09:30~UT on 5 October 2024. 
(b) SolO/EUI FSI, (c)--(d) HRI$_{\mathrm{EUV}}$ 174~\AA\ images, and (e)--(f)
SolO/PHI HRT LOS magnetograms.
In (a), 73.3$^{\circ}$ is the angle between Sun-Earth and Sun-SolO lines, E (W) shows east (west) direction in the SolO FOV, red diamond marks general location of loops L1--L4, and dotted line represents Earth's 1~au orbit.
In (b), red and green rectangles separately denote FOVs of HRI$_{\mathrm{EUV}}$ and of panels (c) and (e).
Pink rectangle AB in (c) indicates the time-slice position for Figure~\ref{fig:measurements}(a).
In (c) and (e), blue rectangles represent FOVs of (d) and (f), and green dotted ellipses enclose southeastern footpoints of loops L1--L2.
In (d), blue arrows denote plasmoids, blue pluses mark cusp structures at two ends of the CS$_{\mathrm{EW}}$, cyan rectangle illustrates Figure~\ref{fig:oscillatory_reconnection} FOV, and the green line CD shows the position of the inset 174~\AA{} intensity profile (diamonds), with the red curve as its linear-background Gaussian fit.
In (d) and (f), blue dashed ellipses outline northwestern footpoints of loops L1--L2 and outer footpoints of loops L3--L4, while green dashed ellipses enclose inner footpoints of loops L3--L4.
P1--P2 (N1--N2) in (e)--(f) denote positive (negative) magnetic fields.
An animation of the unannotated HRI$_{\mathrm{EUV}}$ images (panel (d)) is available, spanning $\sim$1~hr starting at 09:00:02~UT, with 10~s cadence.}
\label{fig:general_information}
\end{figure}

\begin{figure}[h]
\centering
\includegraphics[width=1.0\textwidth]{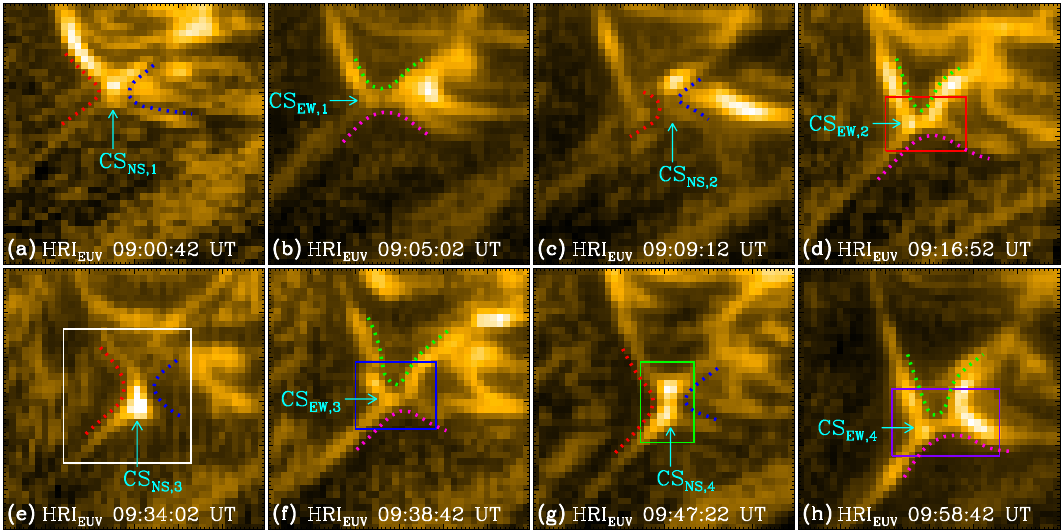}
\caption{HRI$_{\mathrm{EUV}}$ images of the OR. 
Red, pink, blue, and green dotted lines outline loops L1--L4.
Red, white, blue, green, and purple rectangles in (d)--(h) show the light-curve positions for Figures~\ref{fig:periods}(a), \ref{fig:measurements}(f), \ref{fig:periods}(d), \ref{fig:periods}(g), and \ref{fig:periods}(j), respectively.
CS$_{\mathrm{NS,1}}$--CS$_{\mathrm{NS,4}}$ (CS$_{\mathrm{EW,1}}$--CS$_{\mathrm{EW,4}}$) denote CS$_{\mathrm{NS}}$s (CS$_{\mathrm{EW}}$s).
The FOV is denoted by the cyan rectangle in Figure~\ref{fig:general_information}(d).}
\label{fig:oscillatory_reconnection}
\end{figure}

\begin{figure}[h]
\centering
\includegraphics[width=0.8\textwidth]{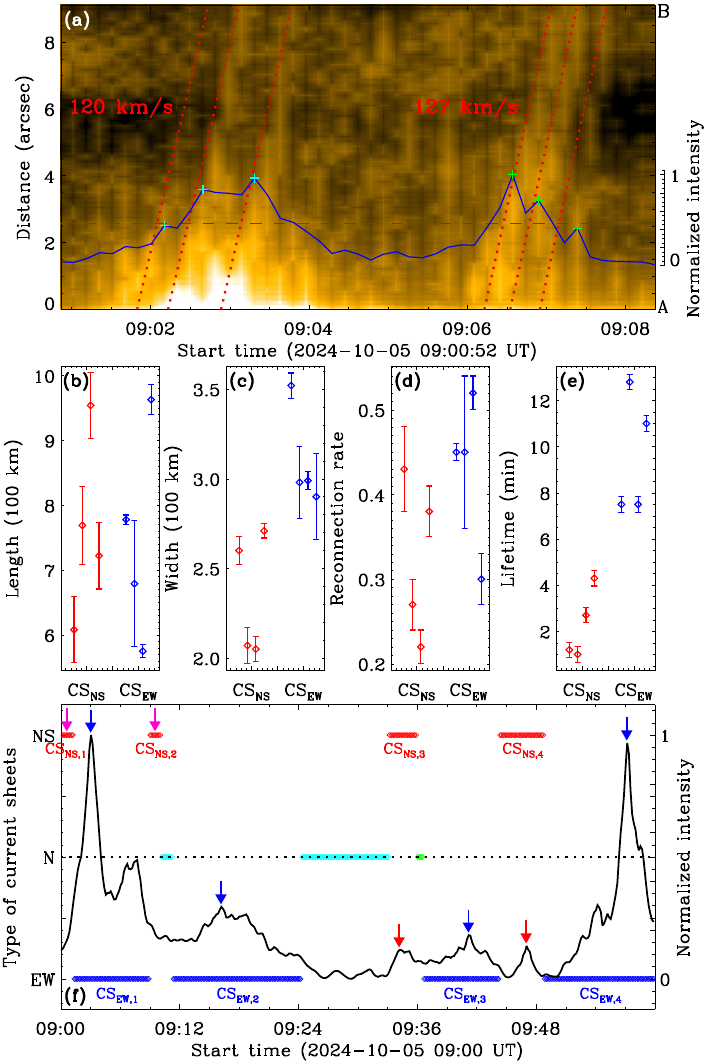}
\caption{Temporal evolution of the OR.
(a) Time slice of HRI$_{\mathrm{EUV}}$ images along direction AB within the pink rectangle in Figure~\ref{fig:general_information}(c).
(b)--(e) Distributions of length, width, reconnection rate, and lifetime of CS$_{\mathrm{NS}}$s and CS$_{\mathrm{EW}}$s (red and blue diamonds).
(f) Temporal evolution of CS types (diamonds), and light curve of the OR region (black line) enclosed by white rectangle in Figure~\ref{fig:oscillatory_reconnection}(e).
In (a), red dotted lines outline plasmoid propagation, and the red dashed line shows the position of the 174~\AA\ intensity profile (blue curve), whose peaks are marked by cyan and green pluses.
In (f), red, blue, cyan, and green diamonds represent CS$_{\mathrm{NS}}$s, CS$_{\mathrm{EW}}$s, surge-obscured intervals, and unidentifiable global topology, respectively.
Blue and red (pink) arrows mark light-curve peaks for CS$_{\mathrm{EW}}$s and CS$_{\mathrm{NS}}$s.}
\label{fig:measurements}
\end{figure}

\begin{figure}[h]
\centering
\includegraphics[width=1.0\textwidth]{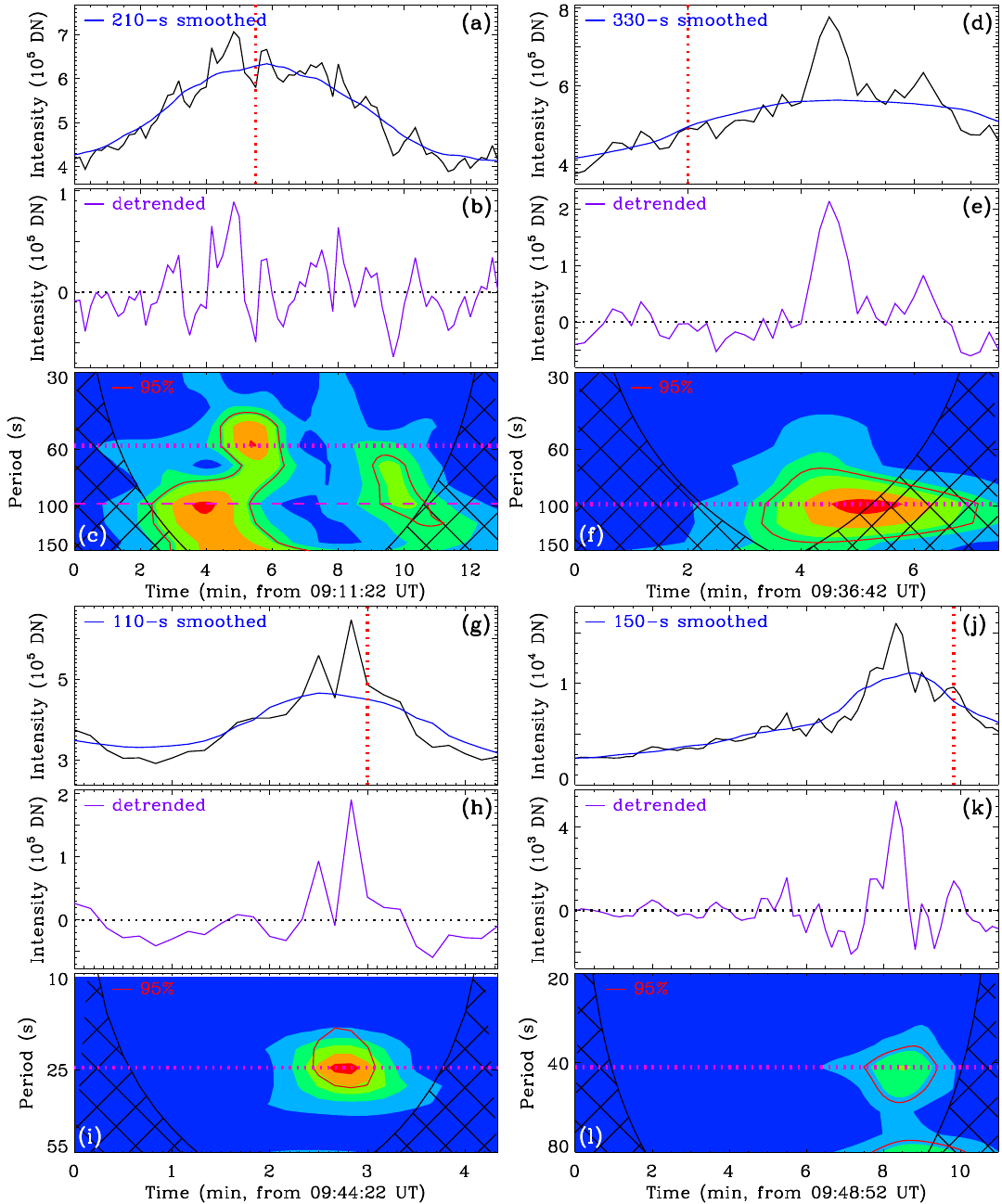}
\caption{Wavelet analysis of the light curves of OR regions.
(a), (d), (g), and (j) Original (black lines) and boxcar-smoothed (blue lines) light curves of OR regions enclosed by red, blue, green, and purple rectangles in Figures~\ref{fig:oscillatory_reconnection}(d) and (f)--(h), with boxcar widths of 210, 330, 110, and 150~s, respectively. 
(b), (e), (h), and (k) Detrended light curves (purple lines) obtained by subtracting boxcar-smoothed curves from the original data.
(c), (f), (i), and (l) Morlet wavelet power spectra of the detrended light curves.
In (a), (d), (g), and (j), red dotted lines indicate the epochs of Figures~\ref{fig:oscillatory_reconnection}(d) and (f)--(h). 
In (c), (f), (i), and (l), pink dotted/dashed lines mark peak periods, red contours show the 95\% confidence level, and cross-hatched regions indicate the ``cone of influence" where edge affects the power.}
\label{fig:periods}
\end{figure}

During each OR phase, QPPs are detected with peak periods of 24.6, 41.4, 58.2, and 98.4~s, consistent with characteristic periods of solar-flare QPPs \citep{2018SSRv21445M}.
Plasmoids formed intermittently in groups within CSs, suggesting the presence of plasmoid instabilities \citep{2016NatPh12847L, 2019AA628A8P}. 
Each group of plasmoids along loops L1 exhibits periods of 20--40~s.
Therefore, QPPs are most likely generated by plasmoids produced during the reconnection process and/or plasmoid-mediated reconnection, rather than by OR itself \citep{2009AA493227M, 2024ApJ965133T, 2025ApJ987148W}.
The difference between plasmoid periods (20--40~s) and QPP periods (24.6--98.4~s) arises because the former are obtained from plasmoid signatures along only loops L1 (see Figure~\ref{fig:general_information}(c)), whereas the latter are derived from the superposition of plasmoid signatures along CSs and loops L1--L4 (see Figure~\ref{fig:oscillatory_reconnection}).
The period similarity to solar-flare QPPs is therefore expected, as plasmoid formation and plasmoid-mediated reconnection within the CSs have also been invoked to explain QPPs in solar flares \citep{2007ApJ671964T, 2019AA628A8P, 2019ApJ872190Z, 2022NatCo137680K}.
Owing to reconnection reversals, plasmoids, generated during different OR phases, propagate along the loops with oscillatory displacements.
This can account for the swaying motion of (quasi-) periodic jets \citep{2012ApJ74930M, 2022AA664A28M}. 

CSs are identified from high-resolution EUV images.
The widths of CS$_{\mathrm{NS}}$s are smaller than those of CS$_{\mathrm{EW}}$s. 
Both values are consistent with those in \citet{2019ApJ874146H, 2025ApJ986197H}, but smaller than those in \citet{2016NatPh12847L, 2022ApJ93585L}.
As noted in Section~\ref{sec:results}, the measured CS widths are substantially overestimated and should be regarded as upper limits.
The lengths of CS$_{\mathrm{NS}}$s and CS$_{\mathrm{EW}}$s are similar. 
Both lengths (measured and deprojected) are smaller than those presented in previous studies \citep{2016NatPh12847L, 2022ApJ93585L, 2019ApJ874146H, 2025ApJ986197H}.
The reconnection rates of CS$_{\mathrm{NS}}$s are therefore smaller than those of CS$_{\mathrm{EW}}$s. 
Both reconnection rates (measured and deprojected) are consistent with those previously reported \citep{2013NatPh9489S, 2021ApJ908213L, 2022ApJ93585L, 2014ApJ797L14T}.
Even after correcting the lengths for geometric projection shortening, the reconnection rates are accordingly systematically overestimated, since the measured CS widths remain upper limits.
Moreover, we note that other steady-state reconnection models, developed based on Petschek-type, Hall MHD, or collisionless models and supported by numerical simulations and in situ measurements such as those from the Magnetospheric Multiscale (MMS) spacecraft, may yield reconnection rates different from the Sweet--Parker aspect-ratio estimate adopted here.
Lifetimes of CS$_{\mathrm{NS}}$s are shorter than those of CS$_{\mathrm{EW}}$s.
This lifetime discrepancy may be jointly determined by the properties and evolution of the reconnection region (e.g., width, length, and reconnection rate) and its surrounding atmosphere, including inflow and outflow regions (e.g., magnetic field, temperature, and plasma density).
In this study, because of the 1~hr cadence of PHI LOS magnetograms, the magnetic field evolution associated with the OR could not be examined.
More OR events associated with high temporal and spatial resolution magnetograms, and also numerical simulations, are needed in the future.

\begin{acknowledgments}

The authors thank the referee for valuable comments that improved the manuscript and Drs. Jingxiu Wang, Song Feng, Lei Ni, and Clara Froment for helpful discussions.
We are indebted to the Solar Orbiter teams for providing the data.
The Active Region Long-term SOOP 2024 was a Solar Orbiter Observing campaign led by C. Froment, X. Li, and H. Eklund, with scientific support and  technical support from C. Fischer, A. Walsh, D. Williams, and all the Solar Orbiter Instruments PIs/teams.
This work is supported by Beijing Natural Science Foundation (grant No.~1262045), 
the National Key R\&D Program of China (grant No.~2022YFF0503002),
the National Natural Science Foundation of China (grant Nos.~12350004, U2031109, 12273060, and 12573059),
the State Key Program of National Natural Science Foundation of China (grant No.~12533010),
China's Space Origins Exploration Program (GJ11020405),
the National Astronomical Observatories, Chinese Academy of Sciences (grant Nos.~E5550601 and E6510601),
and the Specialized Research Fund for State Key Laboratory of Solar Activity and Space Weather.

\end{acknowledgments}


\end{document}